\documentclass[manuscript=article,layout=twocolumn]{achemso}
\usepackage{textcomp}
\setkeys{acs}{articletitle = true}
\usepackage[percent]{overpic}
\usepackage{color}
\usepackage[table]{xcolor}
\usepackage{amsmath,amssymb}
\usepackage{gensymb}

\usepackage{bbold}
\usepackage{hyperref}

\usepackage{xr}

\usepackage{soul}
\usepackage{ifthen}
\newboolean{showannotations}   
\setboolean{showannotations}{false} 
\newcommand*{\added}[1]{%
  \ifthenelse{\boolean{showannotations}}{{\color{blue} #1}}{#1}%
}

\newcommand*{\removed}[1]{%
  \ifthenelse{\boolean{showannotations}}{{\color{red} \st{#1}}}{#1}%
}

\newcommand*{\change}[2]{%
  \ifthenelse{\boolean{showannotations}}{{\color{red}\st{#1}}{\color{blue}#2}}{#2}%
}

\author{\small Patricia Adeoye}
\affiliation{\small Theoretical Division, Center for Integrated Nanotechnologies, Los Alamos National Laboratory, Los Alamos, NM, 87545, U.S.A.}
\alsoaffiliation{\small Department of Chemistry and Biochemistry, North Dakota State University, Fargo, ND, 58503, U.S.A.}

\author{\small Braden M. Weight}
\affiliation{\small Theoretical Division, Center for Integrated Nanotechnologies, Los Alamos National Laboratory, Los Alamos, NM, 87545, U.S.A.}
\email{braden.m.weight@lanl.gov}

\author{\small Dmitri Kilin}
\affiliation{\small Department of Chemistry and Biochemistry, North Dakota State University, Fargo, ND, 58503, U.S.A.}

\author{\small Aaron Forde}
\affiliation{\small Theoretical Division, Center for Integrated Nanotechnologies, Los Alamos National Laboratory, Los Alamos, NM, 87545, U.S.A.}
\email{aforde@lanl.gov}

\author{\small Sergei Tretiak}
\affiliation{\small Theoretical Division, Center for Integrated Nanotechnologies, Los Alamos National Laboratory, Los Alamos, NM, 87545, U.S.A.}
\email{serg@lanl.gov}

\title[An \textsf{achemso} demo]{\large Origins of Circular Dichroism from Chiral Molecules to Periodic Nanostructures  }

\begin{document}

{\footnotesize
\begin{abstract}
Conventional molecular electronic circular dichroism (CD) calculations typically employ an isotropic orientational average, for which the electric-dipole--electric-quadrupole contribution vanishes and the response is dominated by electric-dipole--magnetic-dipole interference. This simplification is not generally valid for oriented finite systems or periodic materials, anisotropy can retain the electric-quadrupole
contribution, while periodicity introduces an additional
band-dispersion contribution associated with the crystal momentum dependence of the electronic states. We present a plane-wave sum-over-states framework, within the independent-orbital approximation, that resolves CD into magnetic-dipole, electric-quadrupole, and band-dispersion contributions applicable for finite and periodic systems. The method is applied to three broadly relevant
origins of chirality,  a localized molecular chiral center, chirality transfer across an interface, and intrinsic chirality in a periodic material. For methyloxirane enantiomers, the calculated dichroism spectra mirror each other as required by enantiomeric symmetry
and are predominantly magnetic-dipole in character. For a quantum dot functionalized by a chiral adsorbate, chirality transfer breaks the global symmetry of the otherwise achiral structure and activates a
strong chiroptical response. For intrinsically chiral $(6,4)$ and $(5,6)$ single-walled carbon nanotubes, the microscopic origin of CD depends strongly on the electromagnetic field propagation direction, where magnetic-dipole and electric-quadrupole terms dominate for propagation perpendicular to the tube axis whereas the band-dispersion contribution dominates for
propagation along the periodic axis. Overall, this work provides a framework for investigating structure-to-property relationships governing chiroptical activity in engineered nanostructures for use in polarization sensitive opto-electronics. 
\end{abstract}
}

\section{Introduction}

Designing nanostructured semiconductors sensitive to the circular polarization of light is of general interest for expanding their functional use in opto-electonic devices. This sensitivity is characterized by circular dichroism (CD), which is defined as the differential absorption of left- and right-circularly polarized light.\cite{Hidalgo2009, Wang2023, Multunas2023,Barron2008} and reflects the molecular ``handedness'' encoded in the spatial arrangement of the nuclei.\cite{Scott2021ECD,Goings2016ECD}
CD probes structural handedness, symmetry, and phase relationships of optical transitions. These properties are relevant in chiral photonics, spin-optoelectronics, and quantum information science, where the coupling between photon helicity and electronic spin / angular momentum can be spin-selective optical processes.\cite{Lodahl2017ChiralQuantum,Aiello2022QuantumLeap,Lininger2023Chirality}. 

Chirality, defined as the property of a structure that cannot be superimposed on its mirror image, can arise from several distinct sources. One such origin is intrinsic to the local atomic arrangement, as in molecules containing stereogenic (or ``chiral'') centers.\cite{Hodecker2016MethylOxirane,Weight2026VisualCD} Another example is global or topological chirality, arising in the overall helical or twisted organization of materials.\cite{Forde2026Helical,Weight2026VisualCD} Finally, chirality can also emerge through symmetry breaking induced by structural distortions, defects, surfaces, or interfaces\cite{Forde2024SurfaceChirality,Weight2026ColorCenter}. In hybrid and low-dimensional materials, chirality can also be transferred from nearby chiral molecular constituents (often ligands or spacing units).\cite{Forde2023ChiralityTransfer} For example, halide perovskite quantum dots are attractive chiroptical systems because quantum confinement and their large surface-to-volume ratio make their optical response highly sensitive to surface chemistry and symmetry-breaking distortions with recent examples in experiment demonstrating the chirality transfer effect \cite{Lu2019,He2017}. The ability to induce chirality into nanostructured, low dimensional semiconductors with favorable optical properties is an attractive concept for the design of chiroptical materials. However, the predictive capabilities of \textit{ab initio} atomistic modeling remain limited, motivating further theoretical and computational advances. 

Optical response properties can be calculated using \textit{ab initio} approaches following various routes. These include coupled perturbed Hartree-Fock (CPHF) or Density Functional Theory (CPDFT).\cite{Karna1991Nonlinear,Sekino1986Frequency,Ferrero2008CPHF} Alternatively, the response can be evaluated using the Sum-Over-States (SOS) or Resolution of Identity (RI).\cite{Multunas2023, Wang2023, Kuzyk2013} The former requires the formulation and solution of multiple coupled equations for the response of the single-particle states to the external field. In contrast, the SOS approach often requires many virtual orbitals (or unoccupied bands) to converge the response function, increasing computational cost and demanding convergence with the basis.\cite{Weight2025AbInitioPolaritons,Weight2023MolecularPolaritons, MontilloVega2025pQED, Otero2019FieldInduced, Dalgarno1971SumStates} Pursuing the latter, as we do in this work, offers simplicity but requires one to carefully converge the calculation of the optical spectra. It should be mentioned that there are alternatives to both aforementioned approaches, such as invoking field-induces orbitals.\cite{Otero2019FieldInduced}
 Extending from a molecular description to periodic materials is not straightforward. First, position-dependent operators that are well-defined for finite systems become problematic under periodic boundary conditions.\cite{Wang2023,Resta1998,Blount1962,Lebedeva2019} Second, 
transition matrix elements acquire an explicit dependence on crystal momentum.\cite{MalashevichSouza2010} 

When performing first-principles modeling, careful consideration of anistoropy must be considered. For randomly oriented molecular systems, the leading electronic circular-dichroism response is conventionally described by the interference between ground-to-excited electric and magnetic transition dipoles (E1--M1).\cite{Scott2021ECD,Weight2026VisualCD}. For ordered systems, such as liquid crystals,\cite{Bauman1996, Kuball1993} or solid state materials, the electric transition quadrupole moment is required due to the appearance of the electric dipole-electric quadrupole term in the multipolar expansion,\cite{Barron2008,Buckingham1971} in which isotropic averaging is not applicable in these systems.



 In this work, we apply the SOS formalism in a plane-wave basis within the independent-orbital approximation to investigate CD across systems varying in dimensionality. We first examine two zero-dimensional systems, \textit{e.g.}, methyl oxirane whose chirality arises from a local stereogenic center,\cite{Hodecker2016MethylOxirane} and a perovskite quantum dot exhibiting ligand-induced chirality.\cite{Forde2022InducedChirality,Forde2023ChiralityTransfer}. Their chiroptical properties have been previously explored using either a similar plane-wave approach\cite{Molteni2022CircularDichroism} or calculated with a local basis set.\cite{Hodecker2016MethylOxirane} Perovskite quantum dots are attractive chiroptical systems where quantum confinement and their large surface-to-volume ratio make their optical response highly sensitive to surface chemistry and symmetry-breaking distortions.\cite{Forde2022InducedChirality} We then explore single-walled carbon nanotubes (SWCNTs), quasi-one-dimensional systems whose chiroptical properties have garnered recent experimental interest.\cite{Wei2016CNTCD,Yao2021RayleighCD} Their tunable optical response and the ability to introduce luminescent defects through covalent functionalization motivate their exploration as platforms for circularly polarized luminescence (CPL).\cite{Settele2021LuminescentDefects} . For these one-dimensional materials, we resolve CD into electric-dipole–magnetic-dipole and electric-dipole–electric-quadrupole interference contributions, together with a band-dispersion term governed by electronic band gradients. we recover the band-dispersion dominance reported for $(6,4)$ by Wang and Yan\cite{Wang2023} and find the same behavior for $(5,6)$.

\begin{figure*}[t!]
    \centering
    \includegraphics[width=\linewidth]{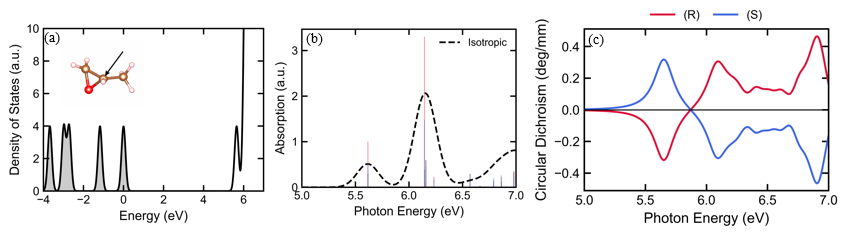}
    \caption{\footnotesize
    \textbf{Chiroptical Activity of Methyloxirane.} 
    (a) Density of states of methyloxirane, with the molecular structure shown as an inset and the stereogenic carbon center indicated. (b) Isotropically averaged absorption spectrum. (c) Circular-dichroism spectra of the (R)- and (S)-methyloxirane enantiomers, exhibiting the characteristic sign reversal of the chiroptical response.
}
    \label{FIG:OXIRANE}
\end{figure*}

\begin{figure*}[t!]
    \centering
    \includegraphics[width=\linewidth]{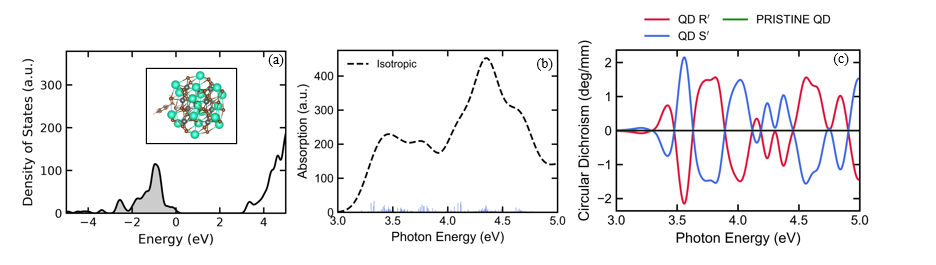}
    \caption{\footnotesize
    \textbf{Chiroptical Activity in Perovskite Quantum Dots.} QD-$R'$ is (R)-MePEA/QD and QD-$S'$ is (S)-MePEA/QD(a) Density of states of the perovskite QD, with the defect-induced chiral structure shown in the inset. The structural defect breaks the symmetry of the pristine quantum dot and generates a  chiral atomic arrangement. (b) Isotropically averaged absorption spectrum of the defected QD. (c) Circular-dichroism spectra of the defect-induced chiral configurations QD-$S'$ and QD-$R'$ compared with the pristine QD.
    }
    \label{FIG:PEROVSKITE}
\end{figure*}

\begin{figure*}[t!]
    \centering
    \includegraphics[width=\linewidth,clip,trim = 0 0.5cm 0 0]{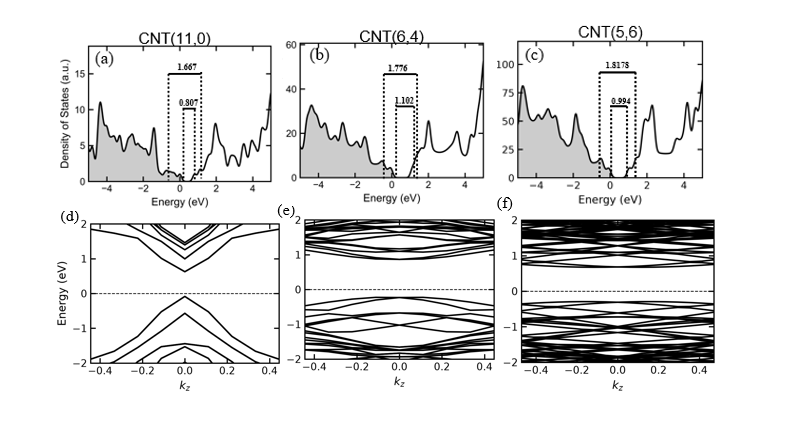}
    \caption{\footnotesize
    \textbf{Electronic Structure and Characteristic Interband Transitions of Achiral and Chiral Single-Walled Carbon Nanotubes.} (a,b,c) Calculated densities of single-particle states for (a) CNT(11,0), (b) CNT(6,4), and (c) CNT(5,6). The indicated energy separations correspond to the first and second interband transition energies, E$_{11}$ and E$_{22}$, obtained from the near-gap valence and conduction subbands. (d,e,f) Corresponding band structures for (d) CNT(11,0), (e) CNT(6,4), and (f) CNT(5,6).
}
    \label{FIG:SWCNT_DOS_DISPERSION}
\end{figure*}

\section{Results and Discussion}

We examine how the structural origin of chirality  is reflected in the microscopic contributions to circular dichroism. 
\textbf{Local Chirality in Finite Systems}: 

Figure~\ref{FIG:OXIRANE} presents results for a zero-dimensional (0D) molecular system, methyloxirane.
Its chirality originates from a localized stereogenic carbon (see arrow in the inset of Figure~\ref{FIG:OXIRANE}a), an example of a local chirality.\cite{Weight2026VisualCD,Weight2026ColorCenter} Methyloxirane exists in two symmetry-related forms, also known as enantiomers, denoted as (R) and (S), which are expected to exhibit identical absorption spectra but equal-and-opposite CD spectra. 

Figure ~\ref{FIG:OXIRANE}a shows the density of states (DOS) in the single-particle picture with occupied and unoccupied (virtual) states represented by filled and unfilled curves, respectively. The valence orbitals are sparse in energy while the frontier virtual orbitals are relatively more dense. 
The absorption spectra, shown in Figure~\ref{FIG:OXIRANE}b is calculated using an isotropic average (see Eq.~\ref{EQ:ABS_ISO} in \textbf{Methods}) addressing the random orientation of the molecules in solution. Figure~\ref{FIG:OXIRANE}c presents the CD spectra for both enantiomers of methyloxirane. The CD spectra is also isotropically averaged (see Eq.~\ref{EQ:CD_ISO} in \textbf{Methods}). The CD of the enantiomers show the expected equal-and-opposite CD intensity. Comparing the spectral features between the CD and the absorption, it is clear that the first absorption feature and the second produce oppositely signed chiroptical responses, while the second and third absorption features share the same sign. The region of small absorption near 6.5 eV showcases a nearly constant chiroptical response. To ensure consistency between our plane-wave approach and the local basis approach used in many molecular computational chemistry codes, we compare the absorption and CD spectra to ORCA\cite{ORCA} which can be found in Supporting Figure~1. Additionally, the computed absorption and CD spectrum compare favorably to gas-phase experimental spectra where the \textit{S$_2$} peak is four times greater in intensity than the \textit{S$_1$} peak, the (R) enantiomer displays a negative optical rotation at the \textit{S$_1$} peak in the CD, and a Cotton effect is observed.\cite{Carnell1991}


\textbf{Chirality Transfer in Finite Systems}: 

Figure~\ref{FIG:PEROVSKITE} presents the results for a 0D perovskite quantum dot
(QD).\cite{Forde2023ChiralityTransfer,Georgieva2018Imprinting} In contrast to methyloxirane, where chirality originates from a localized stereogenic center, the chiroptical response of the QD is induced by the presence of a nearby chiral $\beta$-methylphenethylammonium (MePEA) cation, which can be constructed as (R)- or (S)-enantiomers. To be clear, the excitation is localized to the QD structure. Chirality transfer is to be facilitated by either finite wavefunction overlap or off-resonant dipole-coupling between the QD and with the MePEA ligand.\cite{Tiffany2025InducingCD} These interactions perturb the electronic environment of the otherwise achiral QD, providing an example of molecule-induced chirality transfer. 

Figure~\ref{FIG:PEROVSKITE}a shows the single-particle DOS, with the corresponding QD structure shown in the inset. As expected for the larger inorganic nanostructure, the valence and conduction manifolds are considerably denser than those of methyloxirane. The absorption spectrum of the MePEA-modified QD is shown in Figure~\ref{FIG:PEROVSKITE}  and, similarly to methyloxirane, is calculated using an isotropic average (see Eq.~\ref{EQ:ABS_ISO}) appropriate for a randomly oriented QDs in solution. The spectrum contains several overlapping absorption features between approximately $3$ and $5$~eV, reflecting transitions among the dense valence and conduction states of the QD. 

Although these transitions produce substantial optical absorption, their presence alone does not imply a chiroptical response. Figure~\ref{FIG:PEROVSKITE}c compares the isotropically averaged CD spectra of the (horizontal green line) pristine QD with the two MePEA-modified configurations.   We denote the (\textit{R})-MePEA/QD(red)  and (\textit{S})-MePEA/QD(blue) configurations as QD-$R'$ and QD-$S'$, respectively. The primed labels identify the MePEA enantiomer present at the QD surface. The pristine QD produces vanishingly small chiroptical response throughout the calculated energy range, despite its finite optical absorption, compared to the attached chiral ligand spectra. In contrast, QD- $ R'$ and QD-$S'$ exhibit oscillating positive and negative CD features beginning near the onset of absorption. The responses of QD $R'$ and $S'$ are those of enantiomers, thus further reinforcing the fact that the chirality of the QD's excitonic response is sensitive to the chirality of the ligand. Comparison to molecular code. Direct comparison of the computed results to experiment is challenging due to a confluence of factors. First, in experiment there will be more than a single chiral molecule bound on the surface. Second, for systems with many vibrational and conformational degrees of freedom an averaging over these configurations is generally needed to directly match experimental spectra \cite{Autschbach2009}. Nonetheless, the fact that local basis-set electronic structure approaches have successfully modeled chiroptical signatures in complex $0$D nanostructures, such as Au38 clusters with chiral thiol ligands . \cite{Monti2023} provides confidence that our plane-wave approach can be predictive as well. 

\textbf{Global Chirality in SWCNTs}

We now move to a discussion of quasi-one-dimensional systems, namely SWCNTs. SWCNTs can be intrinsically chiral or achiral depending on the wrapping angle.\cite{Saito1998Electronic} For 0$\degree$ wrapping, \textit{e.g.} (11,0), the SWCNT is achiral; however, for finite angles, \textit{e.g.}, (6,4) and (5,6), the structures are chiral. Furthermore, chiral SWCNTs have enantiomers which obey the notation (n,m)$\leftrightarrow$(m,n). The chirality in chiral SWCNTs is similar to the global chirality of helically arranged systems.\cite{Forde2026Helical,Weight2026VisualCD} 
 This extended helical lattice makes SWCNTs highly attractive for next-generation spintronic and quantum photonic architectures.\cite{Maslyuk2017SpinOrbitCNT} Notably, the inherent spatial helicity of the nanotube framework facilitates the chiral-induced spin selectivity (CISS) effect\cite{Naaman2012CISS}, allowing the SWCNT to act as a highly efficient spin filter where electron transmission is explicitly coupled to the handedness of the tube.\cite{Rahman2018CarbonNanotubesDNA}
In contrast to the finite systems considered above, SWCNTs periodic structures and consequently form dispersive valence and conduction bands, labeled by the crystal momentum along the SWCNT axis direction. Figure~\ref{FIG:SWCNT_DOS_DISPERSION} presents the (Figure~\ref{FIG:SWCNT_DOS_DISPERSION}a-c) single-particle DOS and (Figure~\ref{FIG:SWCNT_DOS_DISPERSION}d-f) band structure for the the (11,0), (6,4), and (5,6) single-walled carbon nanotubes (SWCNTs), respectively. The DOS exhibits the characteristic van Hove features of a one-dimensional electronic structure.\cite{Weisman2003Kataura} The first two interband transitions are identified as $E_{11}$ and $E_{22}$, corresponding to transitions between the first and second pairs of valence and conduction subbands, respectively.\cite{Weight2023ChemicalDopants,Araujo2007ThirdFourth} The calculated interband transition energies are
$E_{11}=0.807$~eV and $E_{22}=1.667$~eV for (11,0),
$E_{11}=1.102$~eV and $E_{22}=1.776$~eV for (6,4), and
$E_{11}=0.994$~eV and $E_{22}=1.818$~eV for (5,6). These energy separations provide reference points for interpreting the low-energy chiroptical features. It should be noted that these single-particle transition energies lack excitonic effects and are likely underestimating the transition energies compared to experiment\cite{Weisman2003Kataura}but are expected to reproduce the correct trends.\cite{Gifford2018Correction}

The band structures in Figure~\ref{FIG:SWCNT_DOS_DISPERSION}d-f illustrate an increased complexity of the chiral nanotubes relative to the achiral (11,0) SWCNT. We find an increased density of states at the frontier bands -- note that change in scale between panels in Figure~\ref{FIG:SWCNT_DOS_DISPERSION}a-c. 
Importantly, we note that the chiral SWCNTs exhibit a weak dispersion/curvature across the momentum $k_z$ coordinate, while the achiral (11,0) exhibits a strong curvature for the same frontier bands. We expect this to provide an increased absorption feature due to the increased DOS at that energy. However, we note that an increased absorption feature does not necessary imply an increased chiroptical response from the same single-particle transition.\cite{Tiffany2025CDDefects}

\begin{figure*}[t!]
    \centering
    \includegraphics[width=\linewidth]{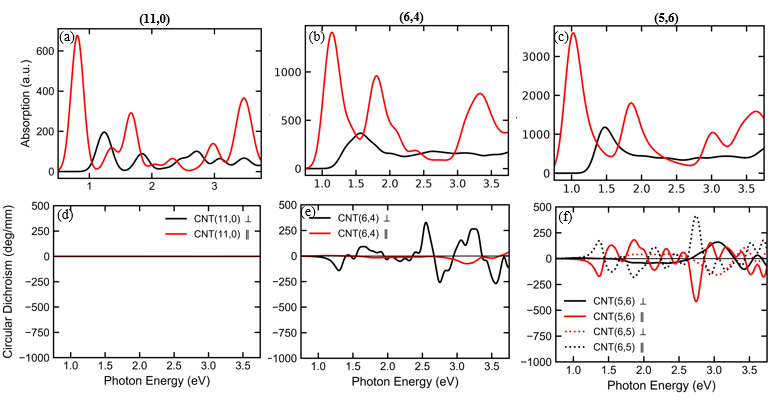}
    \caption{\footnotesize
    \textbf{Polarization-resolved Absorption and Circular Dichroism Response of Achiral and Chiral Single-Walled Carbon Nanotubes. }
    (a,b,c) Calculated absorption spectra of (a) CNT(11,0), (b) CNT(6,4), and (c) CNT(5,6) for light oriented perpendicular and parallel to the SWCNT axis. (d,e,f) Corresponding circular dichroism spectra comparing the achiral CNT(11,0) with the chiral nanotubes: (d) CNT(11,0), (e) CNT(6,4), and (f) CNT(5,6) showing circular dichorism for CNT(6,5)
    }
    \label{FIG:SWCNT_ABS_CD}
\end{figure*}

Figure~\ref{FIG:SWCNT_ABS_CD}a-c shows the corresponding absorption spectra. Unlike the isotropically averaged spectra of the finite systems discussed above, the SWCNT responses are highly anisotropic. With respect to the SWCNT axis ($z$-axis), parallel and perpendicular labels refer to the orientation of the electric-field polarization vector $\hat{q}$ of the probing field relative to the nanotube axis, $\hat{q} \parallel \hat{z}$ and $\hat{q} \perp \hat{z}$, respectively. All three SWCNTs exhibit substantially different spectral profiles for the two polarization directions, reflecting the different transition matrix elements accessed by electric fields oriented along and transverse to the one-dimensional structure. In all cases, we see evidence of the primary interband transitions between van Hove singularities of the same pair and which have transition dipoles along the SWCNT, \textit{e.g.} $E_{11}$, $E_{22}$, $E_{33}$, etc. We also observe the cross-polarized peaks, \textit{e.g.} $E_{12}$, $E_{13}$, $E_{23}$, etc., which have transition dipoles perpendicular to the SWCNT axis, connecting different sets of van Hove singularities.\cite{Kilina2008CrossPolarized}
In all SWCNT chiralities, the strongest absorption feature is the $E_{11}$ spectral band, obtained for $\hat{q} \parallel z$, with generally decreasing-in-intensity $E_{22}$ and $E_{33}$. Compared to finite-system SWCNT calculations which generally show an increasing-in-intensity with increasing energy due to finite-size effects,\cite{Weight2023ChemicalDopants} the periodic calculations here are able to capture the experimental trends in intensity.\cite{Streit2014AbsorptionCrossSections}


Figure~\ref{FIG:SWCNT_ABS_CD}d-f show the corresponding CD spectra for each SWCNT chirality. As expected, the achiral (11,0) SWCNT show negligible chriroptical response while the chiral (6,4) and (5,6) SWCNTs provide a response. Notably, the intensity of the response in the SWCNT systems is 1000$\times$ larger than that of the finite systems discussed above. This is representative of the global chirality, which, as discussed in other works,\cite{Weight2026VisualCD,Forde2026Helical} provides a collective constructive response throughout the system, compared to the deconstructive interference effects arising in local chirality.

Similarly to the QD system discussed above, the chiral (6,4) and (5,6) SWCNTs (Fig.~\ref{FIG:SWCNT_ABS_CD}(e,f)) display a pronounced oscillatory response (\textit{i.e.}, Cotton effect). As before, the response is sensitive to the polarization direction, with the parallel polarization (blue) resulting in a larger response. Both CNT(6,4) and CNT(5,6) nanotubes belong to the same electronic family,
$\left(2n+m\right) \bmod 3 = 1$, and the similar sign of their
lowest-energy CD feature is consistent with this shared classification.\cite{Sato2017}
More generally, the CD sign of a single-wall carbon nanotube depends on
the nanotube type, the specific optical transition, chiral angle, and
transition character, rather than on handedness alone. In finite SWCNT calculations, we attribute this same feature to the large transition electric dipole matrix elements oriented along the SWCNT axis for the $E_{nn}$ bands which amplifies the response compared to the weaker cross-polarized excitations.\cite{Tiffany2025,Tiffany2026Collective,Weight2026Electronegativity}

\begin{figure*}[t!]
    \centering
    \includegraphics[width=0.8\linewidth]{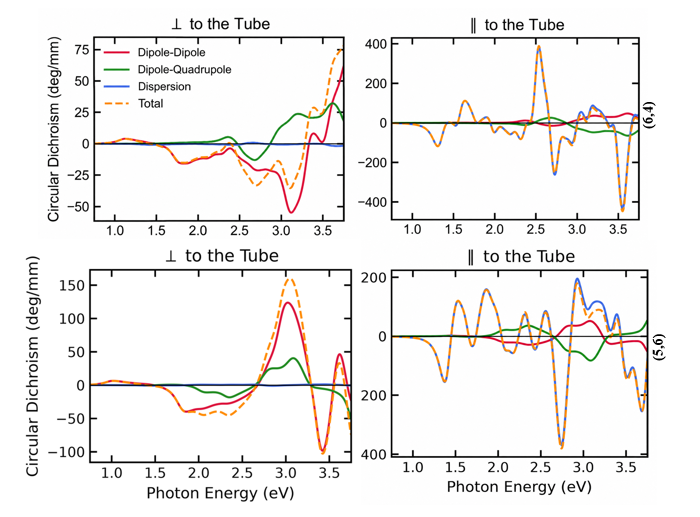}
    \caption{\footnotesize
    \textbf{Components of the Circular Dichroism Response Single-Walled Carbon Nanotubes.}  Circular-dichroism spectra of (a,c) CNT(6,4) and (b,d) CNT(5,6) are shown for (a,c) perpendicular and (b,d) parallel propagation directions of the field. The total (yellow/orange) response in each case is decomposed into its constituents (see Eqs.~\ref{EQ:GAMMA_DIP_DIP}-\ref{EQ:GAMMA_DISPERSION} in \textbf{Methods}): dipole-dipole (red), dipole-quadrupole (green), and dispersion (blue) }
    \label{FIG:SWCNT_CD_COMPONENTS}
\end{figure*}

\textbf{Decomposing the SWCNT Response}
Decomposing the calculated CD spectrum into contributions from multipolar interference and band dispersion reveals which mechanisms govern individual spectral features. This analysis can guide efforts to enhance a CD band at a target photon energy by showing which contributions to strengthen and which opposing contributions to reduce. 

Figure~\ref{FIG:SWCNT_CD_COMPONENTS} decomposes the CD spectra of (6,4) and (5,6) SWCNT into dipole-dipole (Eq.~\ref{EQ:GAMMA_DIP_DIP}), dipole-quadrupole  (Eq.~\ref{EQ:GAMMA_DIP_QUAD}), and band-dispersion contributions (Eq.~\ref{EQ:GAMMA_DISPERSION}). 
In contrast to the finite methyloxirane and QD systems for which the isotropically averaged response only retains the electric dipole-magnetic dipole contributions in the absence of {\bf k}-points since the quadrupole is traceless.

We find that the relative magnitude of each term changes markedly with the direction of light propagation direction $\hat{q}$. For light propagating perpendicular to the nanotube axis, $\hat{q}\perp \hat{z}$ (Fig.~\ref{FIG:SWCNT_CD_COMPONENTS}a,c), the lower-energy CD features are governed primarily by the dipole-dipole contribution. These features represent the contributions in the energy region of the low-energy cross-polarized interband transitions ($0 < \omega < 2$ eV) identified in the absorption spectra, \textit{i.e.}, $E_{12}/E_{21}$. At higher photon energies ($2 < \omega < 5$ eV), the dipole-quadrupole contribution becomes increasingly important. Depending on its sign relative to the magnetic-dipole term, it can enhance or partially cancel the total response. The resulting CD line shape therefore reflects constructive or deconstructive interference between different multipolar contributions. The importance of the dipole-quadrupole contribution in this system reflects the spatially extended and anisotropic nature of the nanotube. Such contributions are suppressed by isotropic averaging in the finite systems considered above, but remain observable for the oriented one-dimensional nanotubes. The $\hat{q}\perp \hat{z}$ geometry therefore represents a regime in which molecular-like magnetic-dipole activity coexists with appreciable higher-multipole contributions.

A qualitatively different response is obtained for light propagating parallel to the nanotube axis, $\hat{q}\parallel \hat{z}$ (Figure~\ref{FIG:SWCNT_CD_COMPONENTS}b,d). Interestingly, the total CD 
exactly follows the dispersion contribution (Eq.~\ref{EQ:GAMMA_DISPERSION}) for both (6,4) and (5,6) SWCNTs over 
all of the calculated spectral range. The dipole-dipole and dipole-quadrupole terms exactly cancel out since they appear with the same magnitudes but with opposite signs. Consequently, the remaining response is determined by the band-dispersion term.\cite{Wang2023}The dispersion term is proportional to the average of the $\mathbf{k}$-space gradients of the electronic bands involved in the transition (Eq.~\ref{EQ:AVERAGE_BAND_GRADIENTS}) and therefore probes how the band energies evolve along the periodic direction; thus, this behavior originates from the one-dimensional periodicity of the SWCNTs. 
 The same qualitative behavior is observed for both (6,4) and (5,6) SWCNTs. 
 

Overall, Figures.~\ref{FIG:SWCNT_DOS_DISPERSION} and~\ref{FIG:SWCNT_ABS_CD} demonstrate an important distinction between ordinary absorption and chiroptical spectroscopy in SWCNTs. The absorption spectra identifies available energies and electric dipole strengths of electronic transitions, but they do not determine the sign of the CD response. CD additionally depends on the orbital angular momentum and quadrupole transition matrix elements, which encode complex information about the symmetries of the system. This sensitivity becomes particularly important in the periodic SWCNTs and motivates the decomposition of the CD response into dipole-dipole, dipole-quadrupole, and dispersion contributions.   The calculated CD spectra are compared qualitatively with reported measurements of enantiomer (6,4) and (6,5) SWCNTs. Experimentally, pronounced CD features occur near the major optical transitions, including $E_{22}$, $E_{33}$, and higher-energy interband transitions, while the two enantiomers display CD spectra of opposite sign. Our calculations similarly predict strong, sign-changing CD features in these transition regions for the chiral nanotubes. In contrast, the achiral CNT(11,0) exhibits negligible CD despite its pronounced absorption peaks. This qualitative agreement supports the assignment of the calculated signals to the intrinsic chirality of the nanotube structure. A direct comparison of absolute peak energies and intensities is not attempted because the present independent-particle
calculations do not include excitonic effects.

\section{Conclusions}

We applied the sum-over-states formalism in a plane-wave basis, within the independent-orbital approximation, to calculate and resolve circular dichroism into electric-magnetic dipole-dipole, electric-electric dipole-quadrupole, and band-dispersion contributions. We explored molecular, nanostructural, and low-dimensional periodic systems to show that dimensionality and anisotropy determine not only the magnitude of the chiroptical response, but also its microscopic origin. Methyloxirane, ligand-functionalized perovskite quantum dots (QDs), and single-walled carbon nanotubes (SWCNTs) illustrate local stereogenicity, interfacial chirality transfer, and extended structural chirality, respectively. Together, these systems reveal how electronic structure, periodicity, and orientational averaging govern the contributions underlying the chiroptical response..

Methyloxirane provides a molecular benchmark, reproducing the opposite CD spectra of its enantiomers and the principal features obtained from molecular electronic-structure calculations. Its isotropic circular dichroism 
is composed solely of the dipole-dipole term since the quadrupole term is traceless (which disappears upon isotropic averaging) and the absence of {\bf k}-points for molecules.
The perovskite quantum dots are simulated similarly in the isotropic limit. The pristine structure (without the chiral ligand) shows negligible chiroptical response, whereas ligand-induced symmetry breaking produces a pronounced, highly oscillatory, chiroptical response and reflects enantiomer-specific signed response.

The chiral (6,4) and (5,6) SWCNTs exhibit a strongly directional response. For light propagating perpendicular to the SWCNT axes (cross-polarized excitations), the lower-energy response is governed mainly by the dipole-dipole term, while the dipole-quadrupole contribution becomes increasingly important at higher energies. For propagation parallel to the tube axis, the total response is dominated by band dispersion, with nearly perfect cancellation between dipole-dipole and dipole-quadrupole contributions. The negligible response of the achiral QD as well as the achiral (11,0) SWCNT provides a complementary symmetry check. These results illustrate why a molecular interpretation based solely on electric-dipole–magnetic-dipole interference can be insufficient for oriented periodic systems.  


The central result is that periodicity does not simply perturb the usual molecular dipole-dipole picture, it introduces dispersion-driven contributions that can dominate the circular-dichroism response. Convergence tests (see Supporting Figure~2) further demonstrate that sum-over-states calculations require a sufficiently large intermediate-state manifold and, for periodic systems, well-converged Brillouin-zone sampling (see Supporting Figure~3) The applied formalism therefore provides a unified framework for identifying the microscopic origins of optical activity from finite chiral systems to periodic dimensional materials. Future work incorporating electron–hole interactions (\textit{i.e.}, excitonic effects) as well as extending the formalism to include visualization of the chiroptical response using the recently developed transition chiral tensor analysis method\cite{Weight2026VisualCD,Forde2026Helical}. These developments would strengthen comparisons with experiment and help connect structural modifications to changes in chiroptical response.

\section{Methods}

For light propagating in the direction $\hat{q}$ with an electric
polarization direction $\hat{e}$ and frequency $\omega$, the absorption
and circular dichroism spectra are calculated as

\begin{equation}
\mathrm{ABS}_{\hat{\mathbf{e}}}(\omega) =
\sum_{ij}e_i \alpha_{ij}(\omega) e_j.
\end{equation}

and

\begin{equation}
\mathrm{CD}_{\hat{\mathbf{e}}}(\omega) =
\operatorname{Im}
\left[
\hat{\mathbf{e}}^{T} G(\omega) \hat{\mathbf{e}}
\right].
\end{equation}

The isotropic response is written as

\begin{equation}\label{EQ:ABS_ISO}
\mathrm{ABS}_{\mathrm{iso}}(\omega) =
\frac{1}{3} \operatorname{Tr} [\alpha(\omega)].
\end{equation}

\begin{equation}\label{EQ:CD_ISO}
\mathrm{CD}_{\mathrm{iso}}(\omega) =
\frac{1}{3} \operatorname{Im} [\operatorname{Tr} G(\omega)].
\end{equation}

The above spectra rely on the following tensors:

\begin{equation}\label{EQ:ALPHA_TENSOR}
\alpha_{ij}(\omega) =
\sum_{nm{\bf k}}
\operatorname{Re}
\left[
d_{nm{\bf k},i}^{*}d_{nm{\bf k},j}
\right]
\delta(\omega - \omega_{nm{\bf k}}).
\end{equation}

and

\begin{equation}
G_{ij}(\omega) =
\frac{2}{c\mathcal{V}\omega}
\sum_{u,v}
\epsilon_{iuv}~
\Gamma_{uvj}(\omega).
\end{equation}

Here, $\mathcal{V}$ is the cell volume, $c$ is the speed of light,
$\epsilon_{ijk}$ is the Levi--Civita tensor, and
$\omega_{nm{\bf k}} \equiv
\epsilon_{m{\bf k}}-\epsilon_{n{\bf k}}$ is the single-particle
transition energy. The total optical-activity tensor is

\begin{equation}
\Gamma_{ijl}(\omega) =
\sum_{\bf k}
\sum_{n\in\mathrm{occ}}
\sum_{m\in\mathrm{unocc}}
W_{nm{\bf k}}\,
\gamma_{nm{\bf k},ijl}(\omega).
\end{equation}

The transition weight is

\begin{equation}
W_{nm{\bf k}} =
w_{\bf k}
\left(
f_{n{\bf k}} - f_{m{\bf k}}
\right),
\end{equation}

where $w_{\bf k}$ is the ${\bf k}$-point weight and
$f_{n{\bf k}}$ is the band occupation. Here, $n$ labels the occupied
bands and $m$ labels the unoccupied bands.
$\{i,j,k,l,\mu,\nu\}$ represent Cartesian components
$\{x,y,z\}$. The Dirac-delta function in
Eq.~\ref{EQ:ALPHA_TENSOR} is broadened by convolution with a Gaussian
function of width $\eta = 0.025$ eV.

There are, in general, three contributions to the
$\gamma_{nm{\bf k},ijl}$ tensor:

\begin{align}
&\gamma_{nm{\bf k},ijl}(\omega) =\nonumber\\
&\gamma_{nm{\bf k},ijl}^{\mathrm{dip-dip}}(\omega) +
\gamma_{nm{\bf k},ijl}^{\mathrm{dip-quad}}(\omega) +
\gamma_{nm{\bf k},ijl}^{\mathrm{disp}}(\omega),
\end{align}

where
$\gamma_{nm{\bf k},ijl}^{\mathrm{dip-dip}}(\omega)$ is the electric
transition dipole and magnetic transition dipole interference term,
$\gamma_{nm{\bf k},ijl}^{\mathrm{dip-quad}}(\omega)$ is the electric
transition dipole and electric transition quadrupole term, and
$\gamma_{nm{\bf k},ijl}^{\mathrm{disp}}(\omega)$ is the band-dispersion
term, which relies on electric transition dipole interactions weighted
by the band-momentum gradients. These are expressed as
\begin{align}\label{EQ:GAMMA_DIP_DIP}
&\gamma_{nm{\bf k},ijl}^{\mathrm{dip-dip}}(\omega) =\\
&d_{nm{\bf k},i}^{*}M_{nm{\bf k},i}{\epsilon}_{lji}
+
d_{nm{\bf k},j}M_{nm{\bf k},j}^{*}{\epsilon}_{lij},\nonumber
\end{align}
\begin{align}\label{EQ:GAMMA_DIP_QUAD}
&\gamma_{nm{\bf k},ijl}^{\mathrm{dip-quad}}(\omega) =\\
&-i\omega_{nm{\bf k}}\nonumber
\left[
d_{nm{\bf k},i}^{*}Q_{nm{\bf k},jl}
-
d_{nm{\bf k},j}Q_{nm{\bf k},il}^{*}
\right],
\end{align}
\begin{align}\label{EQ:GAMMA_DISPERSION}
&\gamma_{nm{\bf k},ijl}^{\mathrm{disp}}(\omega)
=\nonumber\\
&g_{nm{\bf k}}(\omega)\Big[v_{nm{\bf k},j}\mathrm{Im}(d_{nm{\bf k},i}^{*}d_{nm{\bf k},l})\nonumber\\
&~~~~~~~~~~+v_{nm{\bf k},i}\mathrm{Im}(d_{nm{\bf k},l}^{*}d_{nm{\bf k},j})\Big]\nonumber\\
&+\omega_{nm{\bf k}}g_{nm{\bf k}}^{2}(\omega)v_{nm{\bf k},l}\mathrm{Im}(d_{nm{\bf k},i}^{*}d_{nm{\bf k},j}).
\end{align}
The magnetic transition dipole and transition quadrupole tensor can be
calculated from the electric transition dipole elements as
\begin{align}
&M_{nm{\bf k}}
=\nonumber\\
&\frac{i}{4}\sum_{p \neq n,m}\left(2\epsilon_{p{\bf k}}-\epsilon_{n{\bf k}}-\epsilon_{m{\bf k}}\right)\mathbf{d}_{np{\bf k}}\times\mathbf{d}_{pm{\bf k}}
\end{align}
and
\begin{align}
&Q_{nm,ij,{\bf k}}=\nonumber\\
&\frac{1}{4}\sum_{p \neq n,m}\left(d_{np,i,{\bf k}}d_{pm,j,{\bf k}}+d_{np,j,{\bf k}}d_{pm,i,{\bf k}}\right),
\end{align}
respectively, where the magnetic dipole was calculated using the
sum-over-states (SOS) or resolution-of-identity (RI) formalism.
$g_{nm{\bf k}}(\omega)$ is the response function, while

\begin{equation}\label{EQ:AVERAGE_BAND_GRADIENTS}
\vec{v}_{nm,{\bf k}} =
\frac{1}{2}
\big(
\vec{\nabla}_{\bf k} \epsilon_{n{\bf k}} +
\vec{\nabla}_{\bf k} \epsilon_{m{\bf k}}
\big)
\end{equation}
is the average band gradient with respect to the lattice momentum
${\bf k}$. For isolated molecular systems, \textit{e.g.}, methyl
oxirane and the quantum dot,
$\vec{v}_{nm,{\bf k}}=\vec{0}$. For the one-dimensional SWCNT, a
central-difference numerical gradient was used such that the gradient
for the ${k_i}^{\mathrm{th}}$ reciprocal-lattice vector is written as

\begin{equation}
\nabla\epsilon_{n, k_i}
\approx
\frac{
\epsilon_{n,k_{i+1}}-\epsilon_{n,k_{i-1}}
}{
2\Delta k_z
}.
\end{equation}

\subsection{Computational Details}

Electronic-structure calculations were performed using the Vienna
\textit{Ab initio} Simulation Package (VASP)\cite{Kresse1996CMS,Kresse1996PRB,KresseJoubert1999} with the projector
augmented-wave method and the Perdew--Burke--Ernzerhof (PBE)
exchange--correlation functional. Brillouin-zone integrations used a
$[1]\times[1]\times[9]$ ${\bf k}$-point mesh, with the tube axis along
the $z$ direction. Optical calculations were performed from the converged ground-state
electronic structure using \texttt{LOPTICS = .TRUE.}. 
VASP generated the \texttt{WAVEDER} file, containing the $k$-derivative/optical transition
matrix elements between Kohn--Sham states. The \texttt{vasprun.xml},
\texttt{EIGENVAL}, and \texttt{WAVEDER} files were parsed using
\texttt{pymatgen}.

{\bf Supporting Information}
Additional discussion and supporting figures on numerical convergence and comparison between finite and periodic electronic structure calculations.

{\small
\bibliography{main.bib}
}

\end{document}


\textbf{Numerical convergence and broader implications}

The numerical convergence of the sum-over-states (SOS) response is
substantially more demanding than that of the ground-state electronic
structure. This behavior follows directly from the form of the magnetic-dipole
and electric-quadrupole matrix elements, which contain explicit sums over
intermediate electronic states. Consequently, states lying well above the
optical energy window can still contribute indirectly to the calculated CD
response. Convergence therefore requires a substantially larger manifold of
unoccupied states than would normally be needed to describe the ground-state
energy or the lowest optical transitions.

This behavior was observed for all three classes of systems considered here.
For methyl oxirane, the number of bands was increased to as many as
2048 to establish convergence of the calculated response. The perovskite QD
began to show stable spectral features at approximately 512 bands, whereas
the SWCNT calculations required more than 1024 bands before the relative
intensities and line shapes of the individual CD contributions became
stable. These results emphasize that convergence of the total CD spectrum
alone is not sufficient, the magnetic-dipole, electric-quadrupole, and
band-dispersion components must also be individually converged because
changes in one contribution may be partially masked by cancellation with
another.

For the periodic nanotubes, convergence with respect to Brillouin-zone
sampling was examined using $1\times1\times N_k$ meshes with $N_k$ ranging
from 1 to 32 along the nanotube axis. Increasing the sampling density alters
both the resolution of the one-dimensional band dispersion and the
band-gradient terms entering the dispersion contribution. The calculated
spectra became stable at approximately $1\times1\times17$, with the
calculations $1\times1\times33$ providing an additional consistency check.
This convergence is particularly important for the
$\hat{q}\parallel z$ geometry, where the CD response is dominated by
band dispersion and therefore depends explicitly on the
$\mathbf{k}$-dependence of the electronic structure.

Because the number of electronic bands depends strongly on the size of the
simulation cell, particularly for finite systems surrounded by vacuum, the
raw number of bands is not by itself a transferable measure of SOS
convergence. The Supporting Information therefore reports both the number
of included bands and the corresponding energy range of the intermediate
states. This provides a more physically meaningful measure of the electronic
manifold required to converge the response across systems of very different
sizes.

For the finite methyl-oxirane and QD calculations, dipole corrections were
applied to reduce artificial electrostatic interactions between periodically
repeated images. A related consideration is the normalization of the
calculated optical response. Because the present plane-wave formulation
contains the simulation-cell volume, the absolute response reported for an
isolated molecule, QD, or nanotube can depend on the amount of vacuum used
in the supercell. Comparisons within a fixed computational cell therefore
remain meaningful, particularly for spectral line shapes, enantiomeric sign
changes, and the relative magnetic-dipole, electric-quadrupole, and
band-dispersion contributions. Absolute comparisons between systems with
different supercells, however, require an appropriate vacuum-independent
normalization, for example per molecule or per unit nanotube length.

Finally, the present calculations are performed within the
independent-orbital approximation. The calculated transition energies should
therefore be interpreted as single-particle energy differences rather than
fully interacting optical excitation energies. Electron--hole interactions
and quasiparticle corrections can shift the positions and redistribute the
intensities of optical transitions, while spin--orbit coupling may be
particularly important for the Pb-containing perovskite system.
\cite{Li2024Perovskite} These effects will be important for quantitative
comparison with experiment. Nevertheless, they are distinct from the central
mechanistic question addressed here: how the microscopic origin of circular
dichroism evolves from a predominantly magnetic-dipole response in finite
systems to a response in which electric-quadrupole and, ultimately,
band-dispersion contributions become important in a one-dimensional periodic
material.

FIGURES

\begin{figure*}[t!]
    \centering
    \includegraphics[width=0.8\linewidth]{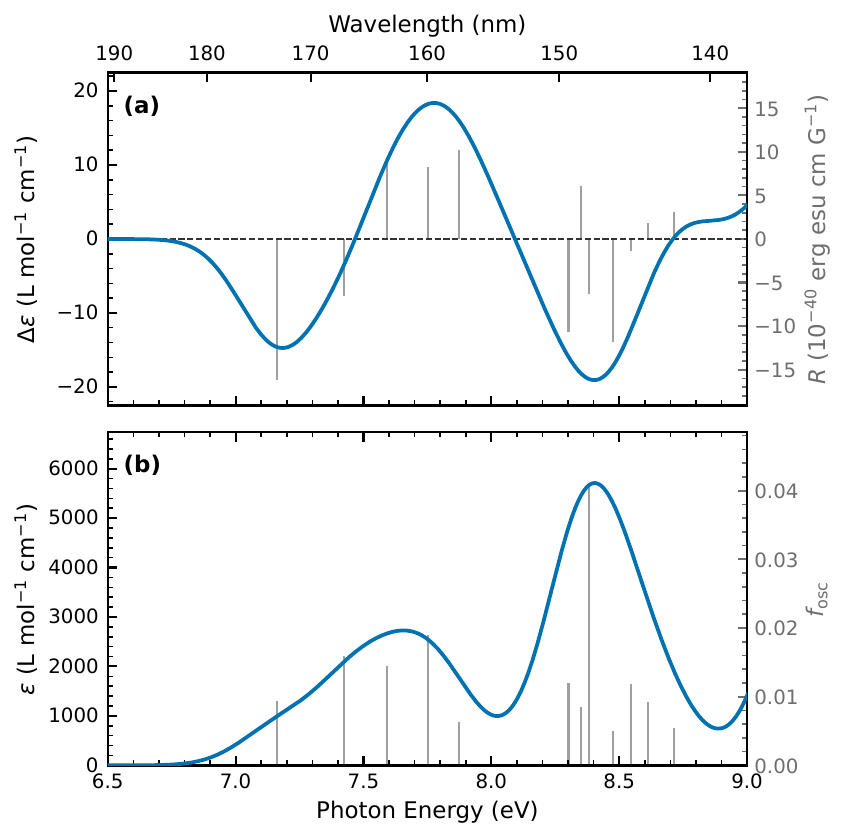}
    \caption{\footnotesize
    \textbf{Circular Dichorism(a) and Absorption(b) Spectra of (\textit{R})-methyloxirane
calculated with ORCA. }}
    \label{FIG:ORCA_METHYL}
\end{figure*}

\begin{figure*}[t!]
    \centering
    \includegraphics[width=0.8\linewidth]{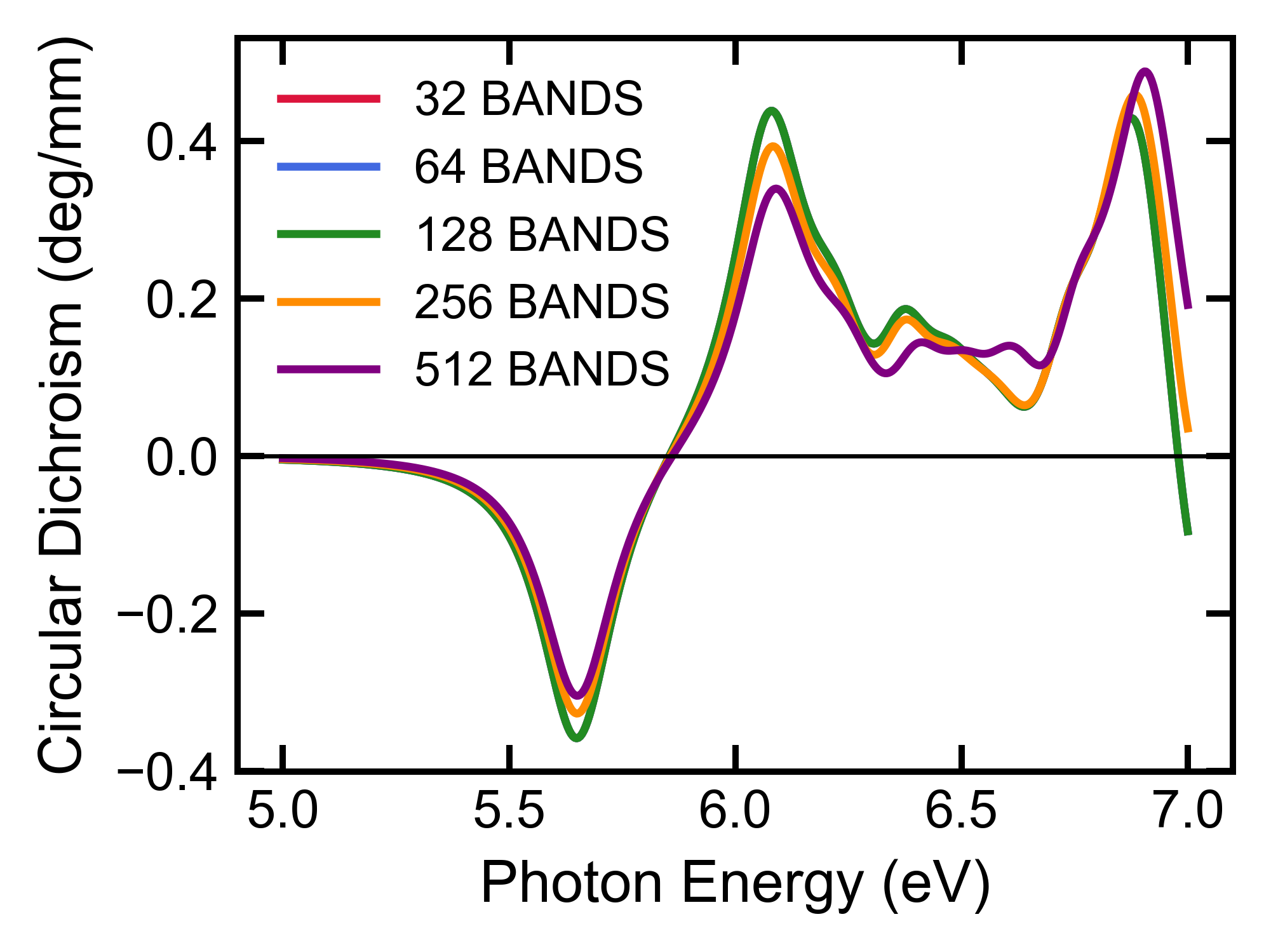}
    \caption{\footnotesize
    \textbf{Band Convergence of R-methyloxirane from 32 bands to 512 bands}}
    \label{FIG:METHYL_BAND_CONVG}
\end{figure*}

\begin{figure*}[t!]
    \centering
    \includegraphics[width=0.8\linewidth]{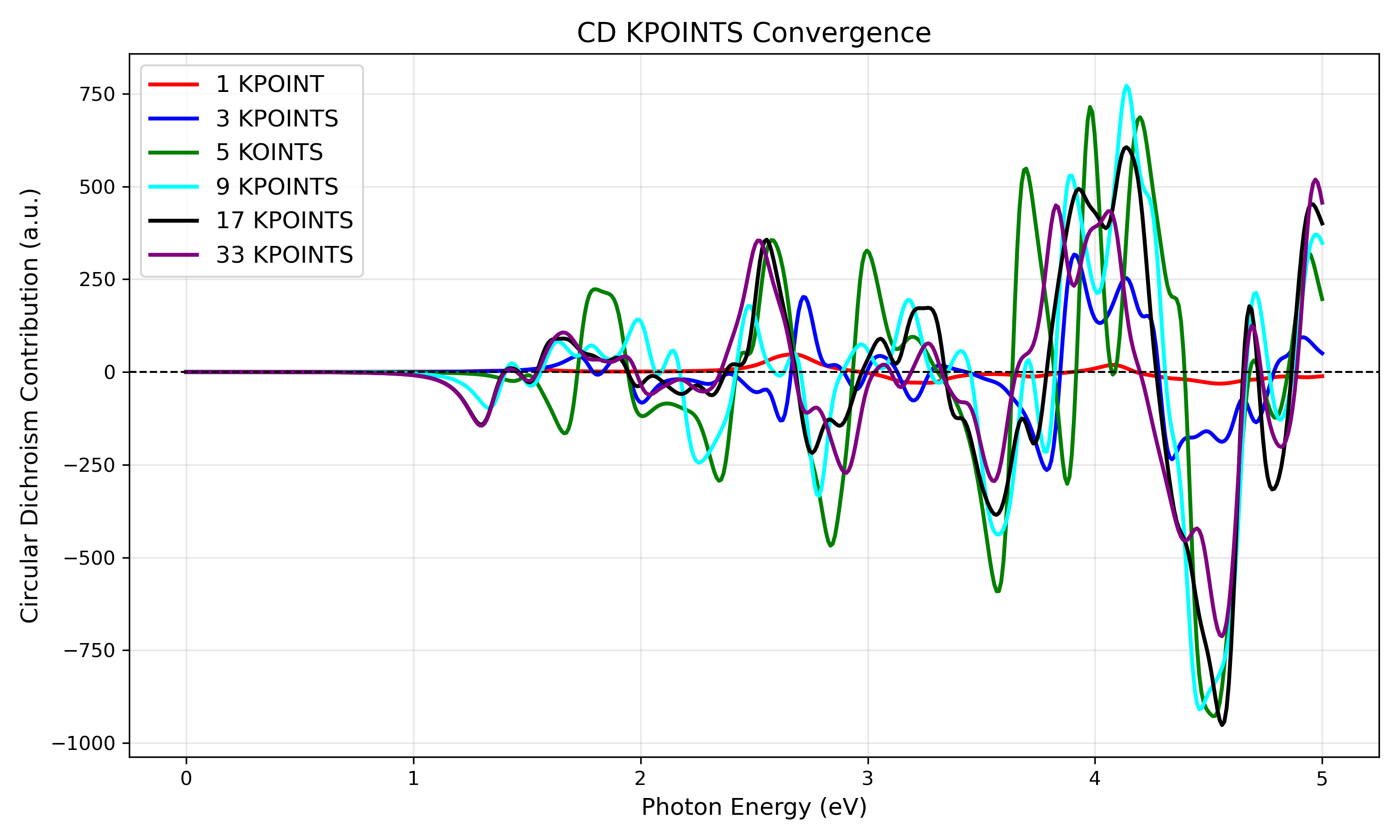}
    \caption{\footnotesize
    \textbf{ Kpoint Convergence of CNT(6,4)  }}
    \label{FIG:CNT_KPT_CONVG}
\end{figure*}

\bibliography{main}